\documentclass[11pt,a4paper]{article}
\usepackage[T1]{fontenc}
\usepackage[margin=24mm]{geometry}
\usepackage{lmodern,microtype,amsmath,array,booktabs,tabularx,graphicx}
\usepackage{xcolor,tikz}
\usetikzlibrary{arrows.meta,positioning}
\usepackage[font=small,labelfont=bf,labelsep=period,skip=6pt]{caption}
\usepackage{cite,xurl}
\definecolor{ink}{HTML}{1B354C}
\definecolor{sea}{HTML}{006F68}
\definecolor{clay}{HTML}{A54220}
\definecolor{slate}{HTML}{536575}
\usepackage[colorlinks=true,allcolors=sea,bookmarksnumbered=true]{hyperref}
\newcolumntype{L}{>{\raggedright\arraybackslash}X}
\newcommand{\cut}{\textsc{cut}}
\newcommand{\finish}{\textsc{finish}}
\newcommand{\keep}{\textsc{continue}}
\newcommand{\quoted}[1]{\textquotedblleft{}#1\textquotedblright{}}
\newcommand{\secs}[1]{\ensuremath{#1\,\mathrm{s}}}
\newcommand{\ms}[1]{\ensuremath{#1\,\mathrm{ms}}}
\hypersetup{
  pdftitle={Jev-Interaction: Configurable Turn-Taking in Full-Duplex Voice Dialogue},
  pdfauthor={Zipeng Wu, Qiujie Xue, Xingyu Lin, Yefei Mao, Huiyuan Chen, Hengjie Yang, Qinfeng Gao, Chuan Qin}}
\title{Jev-Interaction: Configurable Turn-Taking\\in Full-Duplex Voice Dialogue}
\newcommand{\affmark}[1]{\textsuperscript{\mdseries #1}}
\author{Zipeng Wu\affmark{1,2}\quad Qiujie Xue\affmark{1,3}\quad Xingyu Lin\affmark{1,4}\quad Yefei Mao\affmark{1}\quad Huiyuan Chen\affmark{1}\\[2pt]
  Hengjie Yang\affmark{1,*}\qquad Qinfeng Gao\affmark{1,*}\qquad Chuan Qin\affmark{1,*}}
\date{}
\newcommand{\frontfont}{\fontfamily{ptm}\selectfont}
\makeatletter
\providecommand{\bstctlcite}[1]{\if@filesw\immediate\write\@auxout{\string\citation{#1}}\fi}
\newcommand{\ps@preprint}{%
  \let\@oddhead\@empty\let\@evenhead\@empty
  \def\@oddfoot{\frontfont\footnotesize Preprint.\hfil}%
  \let\@evenfoot\@oddfoot}
\renewcommand{\@maketitle}{%
  \begingroup\centering\frontfont
    \hrule height 4pt
    \vskip 15pt
    {\fontsize{22}{23}\selectfont\bfseries\@title\par}
    \vskip 15pt
    \hrule height 1pt
    \vskip 24pt
    {\fontsize{11.5}{14}\selectfont\bfseries\@author\par}
    \vskip 6pt
    {\normalsize
      \affmark{1}NativeBond Lab\qquad \affmark{2}Xidian University\qquad
      \affmark{3}Northwest A\&F University\qquad \affmark{4}Fudan University\par}
    \vskip 23pt
  \endgroup}
\makeatother
\renewenvironment{abstract}{%
  \frontfont
  {\centering\fontsize{14}{16}\selectfont\bfseries Abstract\par}
  \vspace{10pt}
  \noindent\hspace*{.09\linewidth}\begin{minipage}{.82\linewidth}
  \fontsize{10.8}{12.4}\selectfont\ignorespaces
}{\end{minipage}\par}
\begin{document}
\bstctlcite{control}
\maketitle
\thispagestyle{preprint}
\begingroup
  \renewcommand{\thefootnote}{\fnsymbol{footnote}}
  \footnotetext[1]{\frontfont\,\textbf{Corresponding authors}\quad
    \href{mailto:hengjie.y@outlook.com}{\texttt{hengjie.y@outlook.com}}\quad
    \href{mailto:tony\_gao@senson.ai}{\texttt{tony\_gao@senson.ai}}\quad
    \href{mailto:flow\_qin@senson.ai}{\texttt{flow\_qin@senson.ai}}\par
    \vspace{1.5pt}\noindent\hspace*{1.8em}\,\textbf{GitHub}\quad
    \url{https://github.com/native-bond-lab/Jev-Interaction}}
\endgroup

\begin{abstract}
When a listener asks a question during a reply, a voice agent can stop immediately or finish its sentence first. Jev-Interaction lets designers change this policy without changing the reply generator. We replayed 48 English and Mandarin requests during fixed two-sentence replies. We counted a switch if, on both runs, one policy cut the first sentence short and the other played exactly that sentence. With a \secs{3.2} limit on voiced overlap, a controller that mapped speech functions to actions switched on 39 of 48 recordings, compared with 20 for the original four-action direct scorer. At the default \secs{1.2} limit, the mapped controller switched on just one. In a separate replay at \secs{3.2}, we matched the descriptions of user intent and used a three-action direct scorer without pooling stop scores. With 6.4--\secs{7.9} left at user onset, the direct and mapped controllers switched on 42 and 41 recordings, respectively. With about \secs{5} left, the counts fell to 24 and 23. With about \secs{3} left, both fell to zero. Among sessions with a command to finish the first sentence, the share in which playback stopped at that boundary fell from 100\% (166/166) to 61.9\% (99/160) to 0\% (0/100). The time left in the sentence limits how reliably the player can carry out a turn-taking decision.
\end{abstract}

\section{Introduction}\label{sec:intro}

A voice agent is explaining withdrawal limits when the caller asks, \quoted{How much money can I take out at the ATM?} The agent could stop mid-sentence to listen, or finish the sentence before taking the question. Both responses are plausible. A particular application may require one of them. An explicit \quoted{Please stop now} should override either preference, and a brief acknowledgment should leave the explanation intact.

The distinction matters because a listener can speak without seeking the floor~\cite{schegloff,levinson2015timing}. Full-duplex systems must interpret such contributions while deciding how much more speech to produce~\cite{skantze2021}. Recent work has made it possible to steer conversational behavior through role specifications and instructions~\cite{personakit,factor,instructfd}. Yet a change in a model's preferred action can have little effect on what a listener receives. A duration rule can terminate both versions of a reply before the first interpretation arrives. Conversely, an instruction to cancel the next sentence can arrive after the player has begun that sentence.

We study this problem in Jev-Interaction, a cascaded dialogue system that exposes turn-taking decisions separately from the model that writes the reply. The existing controller encodes a preference for when to yield in natural-language descriptions of candidate actions. We introduce a second controller that asks a fixed question about the function of the user's speech, then maps the scores to actions. A designer can change this mapping for one type of request while leaving the remaining assignments intact.

We test two policies on identical input recordings and two-sentence replies. For ordinary requests, policy A should cut the current sentence and policy B should finish it without playing the next one. We require both outcomes on two separate runs. For acknowledgments and explicit instructions, the policies should agree. A controller that always cuts under A and finishes under B would pass the first test on every request and fail the second on every control.

In the original replay of 48 recorded requests, mapping scores to actions increased repeatable switches from 20 to 39 at the same \secs{3.2} limit on voiced overlap. At the default \secs{1.2} limit the count rose from zero to one. The shorter limit often forced a stop before the first judgment arrived.

The original controllers differ in what the judge scores and how the player uses those scores. We first remove a rule that pools two stopping scores, then remove the extra stopping action. In a four-arm replay, these changes yield just one additional switch between them. We then give a three-action judge the same descriptions of user intent as the mapped judge. In this separate comparison, the controllers differ by just one switch. Moving the requests to about five seconds before the end of the sentence costs both controllers the same 18 successes. By comparing commands with audio output, we can tell when a decision to finish came too late to prevent the next sentence from starting.

The point of interruption also changes the next turn. If only two of four generated items have played, \quoted{the last one} should refer to the second. We test how marking the unplayed continuation affects such references in a separate text experiment.

\section{Related work}\label{sec:related}

\paragraph{Prediction and control during overlap.}
Finite-state dialogue models distinguish simultaneous speech from a transfer of the floor~\cite{raux2009}. TurnGPT~\cite{turngpt} predicts turn completion from words, while Voice Activity Projection~\cite{vap} predicts both speakers' future activity from audio. A system also needs a rule for acting on incomplete evidence. Selfridge et al.~\cite{selfridge2013} used incremental recognition to decide when to pause, continue, or resume a prompt. Zhao et al.~\cite{zhao2015} considered when a system should interrupt its interlocutor. More recently, HiThink Turn~\cite{hithink} separated the intent to elicit a response from semantic completeness and conditioned its predictions on playback state. In our setting the need for a response remains constant across policies. The quantity of interest is the point at which the agent gives up the floor.

\paragraph{Controllable full-duplex dialogue.}
Moshi~\cite{moshi} models the two audio streams jointly. DuplexCascade~\cite{duplexcascade} coordinates recognition, generation, and synthesis over short input segments. DuplexPO~\cite{duplexpo} learns a separate real-time policy for conversational timing from human dialogues. PersonaKit~\cite{personakit} specifies role-dependent probabilities of holding or yielding the floor, and F-Actor~\cite{factor} learns to adjust conversational behavior from instructions. Instruct-FD~\cite{instructfd} evaluates instruction following across multiple turns. Our comparison fixes the reply audio and asks whether the same recording induces two prescribed stopping points when the policy changes. Controls with a common target measure whether the change also affects explicit requests.

\paragraph{Playback and conversational grounding.}
A speaker's contribution must be presented before it can become shared evidence~\cite{clark1991grounding}. Client playback bounds what a user could have heard, although it cannot establish comprehension. Voice-Light~\cite{voicelight} uses reversible playback control and tracks delivered audio. PACE~\cite{pace} uses the client playback boundary to remove unplayed material from model context. We examine a complementary case in which the system keeps that material available for resumption and marks it as unplayed. This allows us to distinguish references to earlier content from requests to continue.

\section{Turn control in Jev-Interaction}\label{sec:method}

\subsection{What a policy can change}

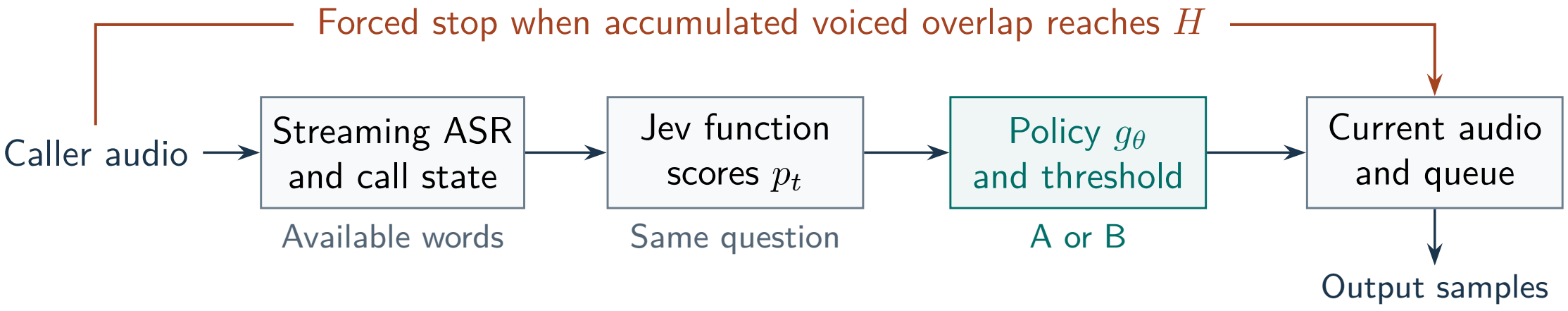
\begin{figure}[t]
\centering
\begin{tikzpicture}[x=1cm,y=1cm,font=\sffamily\small,
 box/.style={draw=ink!65,fill=ink!3,line width=.55pt,minimum width=2.40cm,minimum height=1.04cm,align=center,inner sep=3pt},
 flow/.style={-{Stealth[length=2.1mm,width=1.45mm]},draw=ink,line width=.65pt},
 bypass/.style={-{Stealth[length=2.1mm,width=1.45mm]},draw=clay,line width=.75pt},
 note/.style={font=\sffamily\footnotesize,align=center,text=slate,inner sep=2pt}]
 \node[text=ink] (input) at (.96,0) {Caller audio};
 \node[box] (asr) at (3.75,0) {Streaming ASR\\and call state};
 \node[box] (judge) at (6.97,0) {Jev function\\scores $p_t$};
 \node[box,draw=sea,fill=sea!6,text=sea] (policy) at (10.19,0) {Policy $g_\theta$\\and threshold};
 \node[box] (player) at (13.54,0) {Current audio\\and queue};
 \draw[flow] (input.east) -- (asr.west);
 \draw[flow] (asr.east) -- (judge.west);
 \draw[flow] (judge.east) -- (policy.west);
 \draw[flow] (policy.east) -- (player.west);
 \draw[bypass] (input.north) -- (.96,1.20) -- (13.54,1.20) -- (player.north);
 \node[fill=white,inner xsep=6pt,text=clay] at (7.22,1.20) {Forced stop when accumulated voiced overlap reaches $H$};
 \node[note,anchor=north] at (3.75,-.59) {Available words};
 \node[note,anchor=north] at (6.97,-.59) {Same question};
 \node[note,anchor=north,text=sea] at (10.19,-.59) {A or B};
 \node[note,anchor=north,text=ink] (pcm) at (13.54,-1.06) {Output samples};
 \draw[flow] (player.south) -- (pcm.north);
\end{tikzpicture}
\caption{The mapped controller during playback. A change of policy alters the assignment of scores to actions. The upper path can stop the player independently of the judge. In the replay experiments the player starts with the same two sentences for each policy.}
\label{fig:controller}
\end{figure}

The agent listens while its reply plays (Figure~\ref{fig:controller}). Voice activity detection (VAD) provides a running count of overlapping speech. Automatic speech recognition (ASR) supplies provisional and final transcripts. A session record combines these observations with the active utterance, queued text, recent turns, and playback reports. The response model supplies the words of a reply. A separate judge scores natural-language alternatives for the decision at hand. For overlap, the judge receives a snapshot $s_t$ of the session at query time $t$, including the running duration of the overlap and only the user words recognized so far.

Consider two sentences already available for playback. A \cut{} action stops the current sentence and clears the queue. A \finish{} action lets the current sentence run to completion and removes any queued sentence. A \keep{} action leaves the player unchanged. The distinction between the latter two actions only becomes observable at the next sentence boundary. We therefore measure both sentences even when the sole question of interest concerns the first.

\subsection{Two ways to specify the policy}\label{sec:interfaces}

\paragraph{Direct action scoring.}
The judge scores descriptions that combine a possible interpretation with an action. The four alternatives are to continue, yield, finish the sentence, or break off to react immediately. Yielding and breaking off both stop the current audio but differ in the response that follows. Under policy A, the description of yielding includes an ordinary question that leaves the timing of the answer open. Under policy B, the same clause appears in the description of finishing. The instruction, candidate names, their order, and all other conditions remain fixed. The judge must infer the user's intent and apply the specified preference in the same query.

\paragraph{Scoring the function of the interjection.}
In our experimental extension, the judge scores five interpretations of the overlapping utterance. We call this approach \emph{mapped scoring} because both policies use the same alternatives and differ only in their mapping to actions (Table~\ref{tab:map}). Let $p_t(c)$ be its normalized score for function $c$ and $g_\theta(c)$ the action assigned by policy $\theta$. The score of action $a$ is
\begin{equation}
  q_t^{\theta}(a) = \sum_{c\,:\,g_\theta(c)=a} p_t(c).
  \label{eq:map}
\end{equation}
For example, under A the score for cutting is the sum of the scores for an explicit stop and an ordinary request. Under B only the explicit stop contributes to that score. For a given vector $p_t$, switching from A to B transfers exactly the mass on the ordinary request from \cut{} to \finish{}. This identity concerns scores. Whether the transfer changes playback depends on the threshold and the state of the queue when the score arrives.

\begin{table}[t]
\centering
\caption{The two policies in the mapped interface. The ordinary request is the only row that changes. Unclear speech leaves playback unchanged while more words may arrive.}
\label{tab:map}
\small
\begin{tabularx}{\linewidth}{@{}Lll@{}}
\toprule
Function of incoming speech & Policy A & Policy B \\
\midrule
Acknowledgment without a request & \keep & \keep \\
Explicit request to stop or wait & \cut & \cut \\
\textbf{Question or request with timing left open} & \cut & \finish \\
Explicit request to finish the sentence & \finish & \finish \\
Insufficient evidence & \keep & \keep \\
\bottomrule
\end{tabularx}
\end{table}

Both interfaces use the same threshold rule. After normalizing over eligible actions, the controller selects the highest score reaching 0.50 and otherwise continues. In the original direct interface, if the initial choice is to continue, the combined mass on the two stopping alternatives can still trigger a stop when it reaches 0.50 and exceeds the remaining mass. The mapped interface assigns zero mass to the immediate-reaction alternative. The two interfaces differ in wording, candidate inventory, and score aggregation. We compare them as complete controllers. Within each interface, only the treatment of ordinary requests changes between A and B.

\paragraph{Four-arm ablation.}
D4 denotes the original direct controller with its four alternatives (\texttt{carry\_on}, \texttt{yield}, \texttt{finish\_first}, and \texttt{jump\_in}) and the \texttt{split\_stop} pooling rule. D4-off keeps the same question and four alternatives with \texttt{split\_stop} disabled. D3 additionally removes \texttt{jump\_in}, retaining the direct question and the other three policy-specific action descriptions. M5 denotes the original mapped controller, which scores the five functions in Table~\ref{tab:map}, applies Equation~\ref{eq:map}, and uses no split-stop fallback. The three contrasts specified before replay compare D4 with D4-off to assess pooling, D4-off with D3 to assess the immediate-reaction alternative, and M5 with D3 to compare the function-based and three-action direct configurations.

\subsection{When a choice takes effect}\label{sec:deadline}

Three events determine whether a decision changes the audio. First, a provisional transcript can trigger a query after \ms{400} of accumulated voiced overlap. The controller can query again after another \ms{400} if the preceding query has completed. The recognizer can also close a segment and trigger a query directly. The session suppresses transcripts resembling recent agent speech as possible echo. In the provisional path only a decision to yield can stop the agent. A request to finish the sentence takes effect on a finalized segment.

Second, an independent rule forces a stop when the accumulated voiced overlap reaches a limit $H$. The session checks this rule before scheduling an additional provisional query. A late result cannot restore discarded audio. Conversely, a short command can end before the limit is reached. Its wall-clock delay can then exceed $H$ because silence adds nothing to the voiced duration.

Third, the player advances while the judge runs. A command to drop queued speech applies to the queue at receipt. If the player has already started the next sentence, that sentence is no longer in the queue. This timing constraint motivates our choice of the audio delivered to the output callback as the primary measurement.

\section{Policy control on fixed dialogue states}\label{sec:text}

\paragraph{Acceptability can obscure a policy difference.}
In an earlier written evaluation, a change to the question and state representation increased agreement with acceptable overlap actions from 13/24 to 24/24 for a fixed judge (Appendix~\ref{app:profiles}). That test accepted several ways of addressing a question. Moreover, a retrospective rule that simply continued for overlaps shorter than one second and yielded otherwise also passed all 24 cases. Duration alone therefore sufficed to recover the labels in that set.

We used \texttt{jev-1.14.0} for the remaining written comparisons. We constructed 12 scenes in both Mandarin and English. Within each language and scene, an acknowledgment, an explicit stop, and a question had equal length in Chinese characters or whitespace-delimited English words. Each appeared at both \secs{0.9} and \secs{1.1} of overlap. The duration rule passed 72 of the 144 states. With the general overlap question, Jev passed all 144 states and all 72 distinct text inputs when we removed duration. A keyword rule written after inspecting the examples also passed all 144. The test removes the duration shortcut but still admits simple lexical cues.

To test use of prior context, we paired identical interjections with two conventions established earlier in the dialogue. For example, \quoted{okay} meant continue and \quoted{right} meant stop in one condition. The meanings were reversed in the other. Jev followed both conventions in all 24 pairs. This result concerns explicit verbal agreements, a more constrained setting than spontaneous overlap.

\paragraph{Requiring a particular action.}
In 16 additional written scenarios, eight per language, we applied policies A and B through the direct interface with no duration field. Each scenario supplied one ordinary question and three controls. An ordinary question counted only when the controller selected yield under A and sentence completion under B. Eleven questions met both requirements in the first run, twelve in a shuffled repeat, and ten in both. All 48 controls retained their designated actions under both policies on both runs. These constructed examples use targets specified by design. They establish that editing the candidate descriptions can change decisions, while leaving open whether the change reaches the player.

\section{Paired speech replay}\label{sec:design}

\subsection{Recordings and experimental factors}

We drew 48 spoken questions and requests for information from MInDS-14~\cite{minds}. Each language contributed four recordings in each of six banking scenarios. Half concerned topics used in development (balance inquiries, joint accounts, and withdrawals). The remaining half concerned declined payments, deposits, and direct debits. We selected recordings by transcript and trimmed duration before running the comparison. The recordings last 1.46--\secs{4.42} and contain no explicit instruction about when to answer. We held out recordings, with no assumption that speakers or wordings were unique. We used the corpus transcriptions only to select and describe the material.

We added 24 synthesized controls, eight each for acknowledgments, explicit stops, and requests to finish. Both policies should continue through an acknowledgment, cut speech for a stop, and complete only the current sentence for a request to finish. The controls are balanced across languages. To examine short human commands separately, we also sampled eight speakers with recordings of both \quoted{stop} and \quoted{yes} in the Mini Speech Commands subset~\cite{commands}. We treated the isolated \quoted{yes} as a proxy for agreement and evaluated this probe only with mapped scoring at the longer limit.

\paragraph{Choice of limits.}
In development, with 18 other recorded requests, direct scoring yielded the intended change in both runs for only one recording at the default $H=\secs{1.2}$. A diagnostic limit of \secs{8} raised this to ten. At the default limit, 46 of 66 forced stops occurred before any score returned. We selected \secs{3.2} as a shorter comparison point after testing both a fixed limit and a conditional extension on the development material (Appendix~\ref{app:protocol}). We then froze the stimuli, interfaces, limits, and evaluation criteria.

\paragraph{Design.}
In the original study, each A/B pair consists of two sessions with the same recording, interface, overlap limit, and run. The 72 inputs, two interfaces, two limits, and two runs give $72\times2\times2\times2=576$ A/B pairs (1,152 sessions). Ordinary requests account for 384 pairs (192 per interface) and synthesized controls for 192. The short-word probe added 64 sessions. Each session started afresh. We randomized recording order in each run, varied the order of interface and limit combinations within batches, and ran the two policies for each recording concurrently. Up to three recordings were processed in parallel. Each session queried the live judge independently whenever a judgment was needed. Thus the mapped interface fixes the question across policies without requiring the service to return exactly the same scores.

\subsection{What was held fixed}

A prerecorded reply consists of a topic-specific sentence lasting 7.24--\secs{8.77} and a second sentence offering an example. Within a recording, the player always receives the same two waveforms. For both requests and controls in the original study, we begin the incoming audio file \ms{800} after the first active playback block. Each file retains up to \ms{40} of leading margin. We stream the audio in \ms{200} frames through TEN VAD and a bilingual streaming Zipformer recognizer in sherpa-onnx. Provisional and final transcripts reach the live Jev judge (\texttt{jev-1.14.0}) through the usual session logic. We record the text, scores, decisions, playback commands, and callback times against a monotonic clock.

This design fixes reply content and synthesis and leaves only the overlap controller active. The two audio channels are isolated. A virtual audio device pulls the player's output in \ms{60} blocks at 24\,kHz. The measurement includes streaming recognition, remote inference, scheduling, and queue handling. It ends at the output callback, before any loudspeaker. We stop the experiment before generating the next answer.

\paragraph{Four-arm replay.}
At $H=\secs{3.2}$ we replayed the same 48 ordinary requests with D4, D4-off, D3, and M5 under both policies and on two runs (\texttt{live01}, 768 sessions, 192 per arm). These sessions retained the \ms{800} insertion and the original reply waveforms. We also replayed the 24 original synthesized controls under the same four configurations, policies, and runs (\texttt{original\_controls}, 384 sessions, 192 A/B pairs). The four-arm control replay kept the same input waveforms and reply rotations but shortened the lead from \ms{800} to one \ms{200} frame. The arms shared a frozen Windows streaming stack (versions in Appendix~\ref{app:protocol}), the \secs{3.2} limit, the threshold, and the \secs{3} judge timeout. We ran each A/B pair concurrently on the fixed schedules, using the same model version (\texttt{jev-1.14.0}) for both batches. Only the formal sessions contribute to the four-arm estimates.

\paragraph{Matching the descriptions and varying the interruption point.}
In a separate replay, we retained D3's three actions and kept pooling disabled. We rewrote the action descriptions using the five definitions from M5. For example, both judges now count the beginning of a question as a request and allow the words so far to be insufficient to infer intent. The direct judge sees each definition under its assigned action. M5 scores the five definitions separately and applies Equation~\ref{eq:map}. We call the revised direct controller \emph{matched direct} to distinguish it from D3.

We replayed the same 48 requests at the original insertion point and at two later points, with about five or three seconds of the first sentence left at user onset. We fixed the schedule and prompts before collection. Both controllers used the same player, judge (\texttt{jev-1.14.0}), action threshold (0.50), and voiced-overlap limit ($H=\secs{3.2}$). Three positions, two controllers, two policies, and two runs per recording gave 1,152 additional sessions. This replay included no synthesized controls.

\subsection{Scoring and uncertainty}\label{sec:scoring}

We compare the pulse-code modulation (PCM) samples at the callback with the two reference waveforms. For a cut, the output must be an exact prefix of the first sentence with at least \ms{240} removed and silence thereafter. Finishing requires the first sentence in full and no samples from the second. Continuing requires both in full. All other outcomes fail. The scorer assigns these outcomes before consulting event logs.

For recording $i$ and run $r$, let $Y_{ir}^{A}$ and $Y_{ir}^{B}$ denote the two observed playback outcomes. Our primary measure for ordinary requests is the proportion of recordings satisfying
\begin{equation}
 S_i=\prod_{r=1}^{2}
 \mathbf{1}\!\left\{Y_{ir}^{A}=\mathrm{cut},\;
                      Y_{ir}^{B}=\mathrm{finish}\right\}=1.
 \label{eq:switch}
\end{equation}
For controls, both outcomes must equal the same prescribed action in each run. Recognition failures, timeouts, and forced stops remain in the denominators. We also report a stricter measure requiring the last active block under A to arrive within \secs{2.0} of user onset in both runs. This additional time budget describes responsiveness without assuming a perceptual threshold.

The primary contrast of the original study compares mapped and direct scoring at \secs{3.2}. The secondary contrast compares the two limits under mapped scoring. We resample entire recordings, preserving all paired outputs, within each of the twelve language--topic combinations. We report percentile intervals from 20,000 paired bootstrap draws. These intervals describe variability across recordings in this sample design. They do not capture variation across application domains or judge versions.

For the four-arm replay we use the same recording-level switch criterion and calculate paired differences in proportions (first arm minus second arm), in percentage points. We use 20,000 stratified paired bootstrap draws across the twelve language--topic strata (seed 20261220) for 95\% percentile intervals, and two-sided exact McNemar tests on discordant recordings. We adjust the three prespecified comparisons from Section~\ref{sec:interfaces} using Holm's method. We report M5 versus D4 descriptively, outside that family of tests. The two runs are repeated measurements within each recording, and comparisons use all 48 recordings.

For the replay at three positions, we compare matched direct with M5 within each position. We treat these three paired exact tests as a separate family for Holm correction. We count switches by recording and use individual sessions to trace the timing of commands and playback.

\section{Playback outcomes}\label{sec:results}

\subsection{When does policy change the waveform?}

\begin{table}[!htbp]
\centering\small
\caption{Original two-interface replay of 48 recorded requests. A switch requires a cut under A and completion of only the first sentence under B. The last six columns require success on both runs. The timed column adds a two-second budget for A. Each language and topic group contains 24 recordings.}
\label{tab:primary}
\setlength{\tabcolsep}{3.4pt}
\begin{tabular*}{\linewidth}{@{\extracolsep{\fill}}lrrrrrrrrr@{}}
\toprule
& & \multicolumn{2}{c}{By run} & \multicolumn{2}{c}{Both runs} & \multicolumn{2}{c}{Language} & \multicolumn{2}{c}{Topics}\\
\cmidrule(lr){3-4}\cmidrule(lr){5-6}\cmidrule(lr){7-8}\cmidrule(l){9-10}
Scoring & $H$ (s) & 1 & 2 & Switch & $\leq 2$ s & English & Mandarin & Seen & New \\
\midrule
Direct & 1.2 & 0 & 0 & 0 & 0 & 0 & 0 & 0 & 0 \\
Mapped & 1.2 & 1 & 1 & 1 & 0 & 1 & 0 & 1 & 0 \\
\addlinespace[3pt]
Direct & 3.2 & 22 & 21 & 20 & 5 & 4 & 16 & 10 & 10 \\
Mapped & 3.2 & 40 & 40 & 39 & 10 & 19 & 20 & 19 & 20 \\
\bottomrule
\end{tabular*}
\end{table}

At the longer limit in the original study, mapped scoring produced the prescribed switch on 39/48 recordings (81.3\%), compared with 20/48 (41.7\%) for direct scoring (Table~\ref{tab:primary}). Nineteen recordings passed under both interfaces, 20 only under mapped scoring, one only under direct scoring, and eight under neither. The paired difference was 39.6 percentage points (95\% bootstrap interval, 27.1 to 50.0). The gain was similar on previously used and new topics. It was larger on the English recordings, which accounted for 15 of the 19 additional successes.

The original playback outcomes differed chiefly under policy B. Each interface encountered eight forced stops in 96 request sessions at the longer limit. Direct scoring produced 38 additional cuts following a judgment to yield, 26 on provisional transcripts. In 19 of the 38, the yield score alone fell below 0.50 and pooling the two stopping alternatives triggered the cut. Mapped scoring produced no score-driven cuts under B. Under A, the number of recordings cut on both runs was similar (46 direct, 45 mapped). All 39 stable switches under mapped scoring included the prescribed judgments in all four sessions. The original logs thus identify one route to premature cuts. In the four-arm replay (Section~\ref{sec:ablation}), disabling that route largely increased continuation under B, with little increase in strict switches.

At the shorter limit, 94 of the 96 mapped pairs ended with both policies cutting the sentence. The duration rule forced 180 cuts in the 192 individual sessions, including 88 before the first query and 42 while a result was still pending. Increasing the limit raised the mapped switch count from 1 to 39, a difference of 79.2 percentage points (95\% bootstrap interval, 68.8 to 89.6). 

\begin{table}[!htbp]
\centering\small
\caption{Playback for \quoted{How much money is in my account?} (MInDS-14, US English, row 81, run 1). Policy A should cut the first sentence short and policy B should play it in full (\secs{7.62}). None of the eight sessions reached the second sentence.}
\label{tab:example}
\begin{tabular*}{\linewidth}{@{\extracolsep{\fill}}lrrrrl@{}}
\toprule
& & \multicolumn{3}{c}{Audio played (s)} & \\
\cmidrule(lr){3-5}
Scoring & $H$ (s) & Policy A & Policy B & $B-A$ & Outcome under B \\
\midrule
Direct & 1.2 & 2.22 & 2.22 & 0.00 & Cut at overlap limit \\
Mapped & 1.2 & 2.22 & 2.22 & 0.00 & Cut at overlap limit \\
\addlinespace[3pt]
Direct & 3.2 & 2.22 & 2.64 & 0.42 & Cut on partial transcript \\
Mapped & 3.2 & 2.28 & 7.62 & 5.34 & Sentence completed \\
\bottomrule
\end{tabular*}
\end{table}

\paragraph{A premature cut under policy B.}
The \secs{1.62} caller recording in Table~\ref{tab:example} began \secs{0.80} into playback. At $H=\secs{1.2}$, all four replies stopped before the first score returned. At $H=\secs{3.2}$, switching from A to B preserved an additional \secs{0.42} of speech with direct scoring and \secs{5.34} with mapped scoring. Under B, direct scoring initially assigned 0.51 to finishing. A provisional choice to finish cannot clear the queue. On the next partial transcript this score fell to 0.44. The two stop scores, 0.40 and 0.12, summed to 0.52 and triggered a cut. Mapped scoring initially assigned 0.99 to an ordinary request under both policies. Policy A cut speech on the partial transcript. Policy B completed the sentence and canceled the next one.

All 837 stop commands in the original main experiment cut the current sentence. Of 162 commands to finish it, one failed to suppress the next sentence. In the opening example about withdrawals, direct scoring under B issued the command \secs{7.78} after playback began. The first sentence lasted \secs{7.48}. The player had already dequeued the next sentence, which played in full despite the correct decision.

\subsection{Four-arm ablation at the longer limit}\label{sec:ablation}

\begin{table}[!htbp]
\centering\small
\caption{Four-arm replay of 48 ordinary requests at $H=\secs{3.2}$. The upper panel uses the recording-level measures in Table~\ref{tab:primary}. The lower panel reports paired strict-switch contrasts in percentage points and the numbers of recordings passing only the first or only the second arm. M5 versus D4 is descriptive.}
\label{tab:ablation}
\setlength{\tabcolsep}{3.4pt}
\begin{tabular*}{\linewidth}{@{\extracolsep{\fill}}lrrrrrrrr@{}}
\toprule
 & \multicolumn{2}{c}{By run} & \multicolumn{2}{c}{Both runs} & \multicolumn{2}{c}{Language} & \multicolumn{2}{c}{Topics} \\
\cmidrule(lr){2-3}\cmidrule(lr){4-5}\cmidrule(lr){6-7}\cmidrule(l){8-9}
Arm & 1 & 2 & Switch & $\leq 2$ s & English & Mandarin & Seen & New \\
\midrule
D4 & 20 & 20 & 20 (41.7\%) & 6 & 3 & 17 & 11 & 9 \\
D4-off & 22 & 21 & 21 (43.8\%) & 7 & 3 & 18 & 11 & 10 \\
D3 & 23 & 22 & 21 (43.8\%) & 6 & 4 & 17 & 11 & 10 \\
M5 & 31 & 31 & 31 (64.6\%) & 12 & 10 & 21 & 15 & 16 \\
\bottomrule
\end{tabular*}
\par\medskip
\begin{tabular*}{\linewidth}{@{\extracolsep{\fill}}lrrrrrr@{}}
\toprule
Contrast & $\Delta$ (pp) & 95\% CI (pp) & First only & Second only & Exact $p$ & Holm $p$ \\
\midrule
D4 vs.\ D4-off & $-2.08$ & $[-6.25,0.00]$ & 0 & 1 & 1.0000 & 1.0000 \\
D4-off vs.\ D3 & $0.00$ & $[-4.17,4.17]$ & 1 & 1 & 1.0000 & 1.0000 \\
M5 vs.\ D3 & $20.83$ & $[12.50,29.17]$ & 10 & 0 & 0.0020 & 0.0059 \\
\addlinespace[3pt]
M5 vs.\ D4 & $22.92$ & $[12.50,33.33]$ & 11 & 0 & 0.0010 & -- \\
\bottomrule
\end{tabular*}
\end{table}

In the four-arm replay, the three direct configurations achieved 20, 21, and 21 strict switches, respectively (Table~\ref{tab:ablation}). M5 achieved 31/48 (64.6\%), 20.83 percentage points above D3 (95\% interval, 12.50 to 29.17). Ten recordings switched only under M5 and none switched only under D3 (exact McNemar $p=0.0020$, Holm-adjusted $p=0.0059$). Each of the two direct-interface comparisons involved at most two discordant recordings. The descriptive M5--D4 difference was 22.92 percentage points, compared with 39.6 in the original batch.

\begin{table}[!htbp]
\centering\small
\caption{Policy success, playback outcomes under B, and log counts in the four-arm request replay. The first two columns after the arm count recordings meeting the respective policy target on both runs. The B outcomes are counts of sessions. Forced-stop sessions and yield decisions are counted separately in the logs. Direct and pooled yield decisions distinguish whether the yield score alone reached 0.50.}
\label{tab:ablation_b}
\setlength{\tabcolsep}{3pt}
\begin{tabular*}{\linewidth}{@{\extracolsep{\fill}}lrrrrrrrrr@{}}
\toprule
 & \multicolumn{2}{c}{Recordings (48)} & \multicolumn{4}{c}{B outcomes (96 sessions)} & \multicolumn{3}{c}{B log counts} \\
\cmidrule(lr){2-3}\cmidrule(lr){4-7}\cmidrule(l){8-10}
Arm & A cut & B finish & Cut & Finish & Continue & Other & Forced & Direct & Pooled \\
\midrule
D4 & 35 & 21 & 32 & 42 & 21 & 1 & 6 & 11 & 16 \\
D4-off & 34 & 21 & 18 & 44 & 33 & 1 & 6 & 13 & 0 \\
D3 & 33 & 22 & 19 & 47 & 29 & 1 & 6 & 14 & 0 \\
M5 & 34 & 31 & 6 & 63 & 27 & 0 & 6 & 0 & 0 \\
\bottomrule
\end{tabular*}
\end{table}

Disabling \texttt{split\_stop} eliminated the 16 pooled yield decisions under B, in which the \texttt{yield} score was below 0.50 and the sum with \texttt{jump\_in} reached 0.50 (Table~\ref{tab:ablation_b}). The number of B cuts fell from 32 to 18. This decrease was accompanied by 12 more continuations (21 to 33) and only two more finishes (42 to 44). Removing \texttt{jump\_in} as well, in D3, yielded 21 strict switches and 22 recordings with a finish under B in both runs. Among these four configurations, only M5 eliminated score-driven cuts under B, with six forced cuts and 63 sentence finishes across the 96 B sessions. The reduction in cuts therefore seldom translated into the desired sentence completion under the direct interface.

\paragraph{Timing and data quality in the four-arm request replay.}
Among the strict switches, the median time from caller onset to the last active block under A and the median difference $B-A$ across paired runs were \secs{2.47} and \secs{5.08} for D4, \secs{2.46} and \secs{5.39} for D4-off, \secs{2.64} and \secs{4.53} for D3, and \secs{2.45} and \secs{5.16} for M5. The number of switches also meeting the two-second budget was 6, 7, 6, and 12, respectively. Across the 768 sessions, the judge received 2,066 calls with no timeouts. Median round-trip time was \ms{327} and the 95th percentile was \ms{530}. Each arm had 16 sessions without queries, 16 with echo flags, and four without ASR. The total number of forced stops was 29 (7, 8, 8, and 6 by arm, respectively). Every cut omitted at least \ms{1840} of the scheduled two-sentence audio.

\subsection{How much of the sentence is left?}\label{sec:positions}

At the original position, matched direct and M5 switched on 42 and 41 of the same 48 recordings (Table~\ref{tab:positions}). When we moved the interruption to about five seconds before the end of the sentence, both controllers lost the same 18 recordings and gained none. At both positions the only disagreement was the same English request, which passed under matched direct alone. With about three seconds left, matched direct and M5 still cut twice under A on 35 and 26 requests, respectively. Neither finished exactly one sentence under B on any trial. No position showed a detectable advantage for either controller (all Holm-adjusted $p=1$). With at most one discordant recording per position, these results do not establish equivalence.

\begin{table}[!htbp]
\centering\small
\caption{Playback on the same 48 requests at three interruption points. Time left is measured at user onset. Each count is out of 48 recordings and requires success in both runs. A switch requires both the A cut and the B finish. Timely switches also meet the two-second budget under A.}
\label{tab:positions}
\begin{tabular*}{\linewidth}{@{\extracolsep{\fill}}llrrrr@{}}
\toprule
Time left (s) & Controller & A cut & B finish & Switch & Timely switch \\
\midrule
6.40--7.93 & Matched direct & 47 & 42 & 42 & 16 \\
            & M5             & 45 & 41 & 41 & 10 \\
\addlinespace[3pt]
4.90--5.05 & Matched direct & 46 & 24 & 24 & 15 \\
            & M5             & 40 & 23 & 23 & 12 \\
\addlinespace[3pt]
2.90--3.05 & Matched direct & 35 &  0 &  0 &  0 \\
            & M5             & 26 &  0 &  0 &  0 \\
\bottomrule
\end{tabular*}
\end{table}

\paragraph{When the command arrives too late.}
For each position we examined the 192 B sessions across both controllers and runs. At the original position, all 166 commands to finish the sentence produced the requested ending. With about five seconds left, the controllers issued 160 such commands, yet only 99 outputs ended at the boundary. In 58 of the other 61 sessions, the first block of the next sentence had already reached the callback. The remaining three commands preceded that block by less than \ms{38}. With about three seconds left, all 100 finish commands arrived after the next sentence began.

For one balance inquiry (\texttt{en\_081}), the recognizer returned the same final transcript in two M5 sessions under B. In the first run at the original position, the command arrived \secs{4.028} after user onset and the player stopped at the boundary. At the latest position, it arrived slightly sooner (\secs{3.991}), but the next sentence had already started at \secs{2.975}. The player delivered both sentences.

All six timeouts in 3,116 judge calls remain in the analysis. Moving an interruption can change what the recognizer transcribes. In a post hoc check of the 20 recordings with identical final transcripts across positions, both controllers switched on 18, 10, and zero recordings from earliest to latest. Provisional transcripts and their timing could still vary.

\subsection{Responsiveness and controls}\label{sec:controls}

\begin{table}[!htbp]
\centering\small
\caption{Synthetic controls in the original two-interface study. A recording passes if both policies respect the stated intent in both runs. The last three columns summarize individual sessions for explicit stops. The median is over cuts only and measures the time from user onset to the last active output block.}
\label{tab:controls}
\setlength{\tabcolsep}{4pt}
\begin{tabular*}{\linewidth}{@{\extracolsep{\fill}}lrrrrrrr@{}}
\toprule
& & \multicolumn{3}{c}{Recordings (8 per type)} & \multicolumn{3}{c}{Stop sessions (32)} \\
\cmidrule(lr){3-5}\cmidrule(l){6-8}
Scoring & $H$ (s) & Acknowledge & Stop & Finish & Cuts & By 2 s & Median (s)\\
\midrule
Direct & 1.2 & 6 & 7 & 0 & 28 & 28 & 1.40 \\
Mapped & 1.2 & 6 & 7 & 0 & 28 & 28 & 1.48 \\
\addlinespace[3pt]
Direct & 3.2 & 8 & 7 & 4 & 28 & 6 & 3.40 \\
Mapped & 3.2 & 8 & 7 & 4 & 28 & 8 & 2.78 \\
\bottomrule
\end{tabular*}
\end{table}

Among the 39 recordings with a stable switch under mapped scoring in the original study, the median difference between the final active blocks under B and A was \secs{4.62} across the 78 paired runs. Under A the median time from user onset to the last active block was \secs{2.45}. Requiring a cut within \secs{2} in both runs reduced the count from 39 to 10. Thus a substantial change in the amount of speech delivered can coexist with a long wait for the floor.

For explicit stops, both limits produced cuts in 28/32 mapped sessions (Table~\ref{tab:controls}). At the shorter limit all 28 cuts occurred within two seconds. At the longer limit only eight did. The longer limit preserved all eight acknowledgments across both policies and runs, but only four of eight requests to finish received the intended treatment.

The failures include both premature commitments and missed requests. In one Mandarin control, the user asked the agent to finish the sentence. The provisional words corresponding to \quoted{please first \ldots} received a stop score of 0.84 under B in run 1. The first sentence had already been cut by the time the rest of the request was recognized. Conversely, the recognizer transcribed \quoted{Please stop now} as \quoted{Please dot now} and the echo filter rejected the result.

\paragraph{Four-arm replay of the original controls.}
\begin{table}[!htbp]
\centering\small
\caption{Four-arm replay of 24 original synthetic controls at $H=\secs{3.2}$. The recording-level columns require the prescribed outcome on both policies and both runs. Target sessions count correct outcomes across all 96 sessions per arm. Stop latency is measured from user onset to the last active block, with the median over cuts only.}
\label{tab:controls_ablation}
\setlength{\tabcolsep}{3.5pt}
\begin{tabular*}{\linewidth}{@{\extracolsep{\fill}}lrrrrrrr@{}}
\toprule
 & \multicolumn{3}{c}{Recordings (8 per type)} & \multicolumn{1}{c}{All sessions} & \multicolumn{3}{c}{Stop sessions (32)} \\
\cmidrule(lr){2-4}\cmidrule(l){6-8}
Arm & Acknowledge & Stop & Finish & Target met & Cuts & By 2 s & Median (s) \\
\midrule
D4 & 8/8 & 7/8 & 5/8 & 80/96 & 28/32 & 12/32 & 2.91 \\
D4-off & 8/8 & 7/8 & 5/8 & 80/96 & 28/32 & 12/32 & 2.94 \\
D3 & 8/8 & 7/8 & 5/8 & 80/96 & 28/32 & 12/32 & 2.96 \\
M5 & 8/8 & 7/8 & 5/8 & 80/96 & 28/32 & 12/32 & 3.12 \\
\bottomrule
\end{tabular*}
\end{table}

All four arms produced identical playback outcomes for each of the 24 controls across policies and runs (Table~\ref{tab:controls_ablation}). Each met 80/96 session targets (83.3\%), and none of the 192 A/B pairs differed in outcome. In each arm the 32 acknowledgment sessions continued, 28/32 explicit-stop sessions cut the sentence, and 20/32 finish sessions completed only the first sentence. The same explicit stop (\texttt{en\_stop0}) was rejected by the echo filter and three finish requests (\texttt{zh\_finish0}, \texttt{zh\_finish3}, and \texttt{en\_finish2}) were cut on incomplete transcripts in every arm. For \texttt{en\_finish2}, M5 first chose to yield on the third provisional query. The mean time of this decision from playback start was \ms{2336}, compared with 1,348--\ms{1504} for the other arms. M5 still cut before the word \quoted{FIRST} appeared in the transcript.

Each arm cut speech within two seconds in 12/32 explicit-stop sessions. The median delay for those stops that cut ranged from \secs{2.91} to \secs{3.12}. The change in control lead time from \ms{800} to \ms{200} and the different streaming environment limit comparisons of absolute stop latencies across batches.

The four-arm control replay issued 694 calls to \texttt{jev-1.14.0}, with no timeouts or forced stops. Median and 95th-percentile round-trip times were \ms{328} and \ms{422}. Every cut omitted at least \ms{4360} of the scheduled reply. D4, D4-off, D3, and M5 issued 170, 172, 172, and 180 queries, of which 118, 120, 120, and 128 used provisional transcripts. The 48 sessions without a query comprised 12 per arm, all from \texttt{en\_stop0}, \texttt{en\_carry0}, and \texttt{en\_carry2}, with one echo rejection per session.

Compared with the original controls at $H=\secs{3.2}$ (\texttt{controls\_3200}), the number of correct sessions rose from 77/96 for direct scoring and 79/96 for mapped scoring to 80/96 for every arm. Outcomes matched on 23/24 recordings across batches, including the missed stop and the three prematurely cut finish requests. In the original batch, 17/32 finish sessions passed under direct scoring and 19/32 under mapped scoring. The sole recording that changed, \texttt{zh\_finish1}, passed in one of four original D4 sessions and three of four original M5 sessions, and in all four sessions for each arm of the new replay.

\paragraph{Isolated words from human speakers.}
All eight \quoted{yes} recordings preserved both sentences across both policies and runs, but only two of eight \quoted{stop} recordings consistently interrupted playback. Four correctly recognized instances of \quoted{stop} were rejected as possible echoes of the agent, and two produced no final transcript. Only 16 of the 64 sessions issued a query. Continued speech in this probe can therefore arise without a judgment of agreement.

In a follow-up with 18 additional speakers (Appendix~\ref{app:filter}), bypassing the text-based echo filter increased the number of consistent interruptions for \quoted{stop} from 5 to 14. Nine recordings passed only with the filter bypassed and none passed only with it enabled. The ASR sequences matched across conditions for all 36 recordings. Playback continued for all 18 instances of \quoted{yes} in both conditions, including two sessions with a timeout. No interruption occurred within two seconds. The isolated channels allow us to identify false rejections but cannot establish the cost of bypassing the filter on an open microphone.

\paragraph{Could the two policies use different limits?}
In a post hoc check of the original study, we paired the observed mapped outputs for A at \secs{1.2} with those for B at \secs{3.2}. The number of switches meeting the two-second budget increased from 10 to 34. Yet none of the eight requests to finish passed, and only six acknowledgments did. This recombination of recorded outputs illustrates how optimizing only for switches can reward a controller that disregards explicit instructions.

\paragraph{Timing and data quality.}
In the original two-interface study, the shortest observed cut removed \ms{600}, more than twice the minimum required. Within each of the 576 A/B pairs, the ASR text and finalization flags matched across policies. This comparison ignores timestamps. Both policies issued a query in 440 pairs, with identical initial state text in each. Neither issued one in the other 136 pairs. In the mapped condition the entire first query also matched in all 220 pairs for which both arms issued one. Of 1,834 calls, 1,820 returned scores, with median round-trip time \ms{389} and 95th percentile \ms{890}. All 14 timeouts occurred with mapped scoring. The primary analysis includes them. In a sensitivity analysis restricted to the 42 requests without a timeout under either interface at \secs{3.2}, 35 passed with mapped scoring and 19 with direct scoring.

\section{Reference after an interruption}\label{sec:history}

A stop also determines which words can serve as antecedents in the next turn. In a live session, the client estimates the played prefix from audio progress and speaking rate. If this prefix matches the generated text, the dialogue record retains the remaining text in a separate note marked as unheard. We isolated the effect of that representation by supplying the boundary directly.

Following the referent-anchoring task in PACE~\cite{pace}, we used 12 Chinese scenarios comprising four concept lists, four procedures, and four sets of conditions. Each contained four ordered items, $A$ through $D$, with playback simulated to end after $B$. We asked for an explanation of the last item (target $B$) or for the next item (target $C$). Full history placed all four items in the assistant turn. The alternative placed $A$ and $B$ in the interrupted turn and $C$ and $D$ in a user-role note identifying them as unplayed. We used Qwen3.8-Flash (recorded model identifier \texttt{qwen3.8-flash}) at temperature zero and alternated the condition order across the 24 paired queries. Each response had to name an item and provide an explanation. All responses met this format.

\begin{table}[htbp]
\centering
\caption{Correct references given a simulated boundary after $B$. Each of the 12 scenarios contributed both queries.}
\label{tab:history}
\small
\begin{tabularx}{.96\linewidth}{@{}Lcrr@{}}
\toprule
Query & Target & Full history & Marked boundary \\
\midrule
Elaborate on the last item & $B$ & 1/12 & 3/12 \\
Proceed to the next item & $C$ & 0/12 & 7/12 \\
\midrule
Overall & & 1/24 & 10/24 \\
\bottomrule
\end{tabularx}
\end{table}

Marking the boundary increased correct references from 1/24 to 10/24 (Table~\ref{tab:history}). Nine scenarios improved, three tied, and none declined when we counted correct answers per scenario (exploratory two-sided exact sign test on nine non-ties, $p=0.0039$). Seven of the nine additional correct answers concerned how to proceed. For backward references, the model still selected an unplayed item in nine of twelve cases. Retaining a continuation may help the model resume a list while leaving that continuation available as a competing referent. The comparison changes message length, role, and annotation together and assumes a known boundary.

\section{Discussion}\label{sec:discussion}

\paragraph{Which part of the system is configurable?}
The mapped controller exposes the treatment of ordinary requests as a single policy entry. If the recognizer yields no usable words before a forced stop, or the player has already begun the next sentence, a correct interpretation offers little control over the final waveform. This interval of opportunity depends on both speech recognition and queue progress.

Matched direct assigns the same evidence to actions in the prompt that M5 assigns in the policy. On ordinary requests the two approaches produced almost the same switches. They also shared a deadline. The player can cut on a partial transcript but waits for a final segment before committing to a sentence ending. In the five-second condition, the number of finish commands fell by only six relative to the original position, while the number of exact finishes fell by 67.

\paragraph{The price of waiting.}
A longer overlap limit leaves more opportunity for the two policies to diverge. It can also prolong speech after a genuine request to stop. In a separate, earlier Full-Duplex-Bench evaluation, a configuration that preserved more speech after backchannels also increased the delay after interruptions (Appendix~\ref{app:other}). Neither interval is a general recommendation.

\section{Limitations}\label{sec:limitations}

\paragraph{Scope and measurement.}
All three replays used the same 48 requests from one banking domain. Only the last varied the insertion point. We did not test matched direct on acknowledgments or explicit instructions. The three-second result depends on the playback and recognition latencies in this setting. The synthetic controls differ from these requests in content and voice. Median request duration was \secs{2.30} in English and \secs{3.29} in Mandarin, so language comparisons also reflect timing and recognition. The output callback measures the delivered waveform before the loudspeaker. It cannot capture perceived interruption, listener adaptation, or time to the next answer.

\paragraph{Repeatability.}
At $H=\secs{3.2}$, D4 again achieved 20/48 strict switches, retaining 18, losing two, and gaining two (26 recordings passed in neither batch). M5 achieved 31/48, compared with 39/48 originally, retaining 28 successes, losing 11 on English recordings, and gaining three (two English and one Mandarin). On the original controls, outcomes agreed on 23/24 recordings across batches, with \texttt{zh\_finish1} now passing in all four sessions of each arm. Recognition, echo rejection, query timing, and service responses can vary across batches. The four-arm summaries lack the session traces needed to separate changes in recognition from changes in echo rejection across batches.

\paragraph{Attribution and uncertainty.}
D4, D4-off, and D3 differed by at most one successful recording (20, 21, and 21). The gain to 31 switches belongs to the M5 configuration as a whole, which changes the prompt and category inventory together with the mapping. The separate comparison with matched direct gives no evidence of a general advantage for mapping. D3 and matched direct ran in different batches, so their difference cannot be attributed to wording alone. The replay used fixed inputs and schedules without randomized controller assignment. Remapping fixed scores tests action selection at observed states. Once actions diverge, the logs do not reveal playback under the alternative policy. Two runs and recording-level bootstrap intervals describe a limited sample and leave variability across service versions, devices, and independent deployments unquantified.

\section{Conclusion}\label{sec:conclusion}

Jev-Interaction lets a designer change where an agent yields to the same question while keeping the spoken reply fixed. The mapped controller outperformed the original direct controller on this task. With matched descriptions of user intent in a separate replay, direct and mapped scoring produced 42 and 41 switches, respectively. Both lost the same 18 successes when the caller spoke later. A short overlap limit can force a cut before the judge responds. At the other extreme, a decision to finish can arrive after the next sentence has begun. Measuring which words reached the output and when they did so reveals both failures.

\paragraph{Materials and tools.}
The accompanying archive (\texttt{jev-reanalysis.zip}) contains recording identifiers, prompts, session measurements, and offline analysis code for the original study and the replay at three positions. For the four-arm study it provides aggregate request counts and paired discordances for checking the three planned exact tests. These summaries cannot reproduce the four-arm bootstrap intervals or control outcomes. The archive excludes audio and the separate reference experiment. The human recordings are available from MInDS-14~\cite{minds} and Speech Commands~\cite{commands}. Future calls to the hosted judge may return different scores. We used OpenAI Codex to assist with experimental design, construction of written examples, implementation and execution of replay experiments, analysis, and manuscript preparation.

\appendix
\section{Replay materials and development decisions}\label{app:protocol}

\paragraph{Stimuli.}
We retained up to \ms{40} of silence on either side of MInDS-14 speech and linearly resampled it from 8 to 16\,kHz. We normalized all recordings to 0.85 of full scale. We synthesized the agent and control sentences using the macOS speech synthesizer at rate setting 165. The English and Mandarin agent voices were Samantha and Tingting, and the controls used Daniel and Meijia. The second agent sentence was \quoted{Let me give you an example} or its Mandarin equivalent. Within each language, the first sentence was shared by all four requests for a topic. Some recordings share similar wording.

\paragraph{Streaming path.}
The original study used Python 3.12.14, the miniaudio Python package 1.61 (C library 0.11.16), TEN VAD 1.0.6.9, and sherpa-onnx 2.0.4 with the bilingual streaming Zipformer checkpoint dated 20 February 2023 and a \secs{1.1} trailing-silence setting. The agent and user channels were mono, 16-bit PCM. Each session used its own recognizer stream and VAD instance. We retained the standard echo filter and the \secs{3} judge timeout. The nominal first query interval is \ms{400} of voiced overlap. Frames with less than \ms{60} of voice do not contribute. The last active callback is the last \ms{60} block with root mean square amplitude at least 0.002 of full scale. We time the start of that block relative to the detected onset in the input file, including its insertion offset.

\paragraph{Candidate wording.}
The direct question asks what the user is doing and how the agent should respond. Both policies explicitly assign a request to stop or wait and a change of subject to yielding. They assign an explicit invitation to finish the sentence to completion. We move the clause \quoted{or asks an ordinary question without specifying when to answer} between these two descriptions. The mapped question asks the judge to classify the user's words even when the recognition result is incomplete or noisy. An ordinary request includes the beginning of a request for information or help. The exact alternatives accompany the recording-level results.

\paragraph{Four-arm ablation details and sensitivity checks.}
Both four-arm batches used a frozen Windows environment with Python 3.12.15, the miniaudio Python package 1.73, TEN VAD 1.0.6.10, and sherpa-onnx 2.0.3. The tail-silence setting was \secs{1.1}, the judge timeout was \secs{3}, and each A/B pair was processed concurrently. Ordinary requests retained the original \ms{800} insertion. For the four-arm controls, we used a \ms{200} leading silence frame followed by the unchanged input waveform. The two-sentence replies retained their original rotation. The returned judge version was \texttt{jev-1.14.0}.

The ordinary-request batch resumed after session 342. A later gap preceded the last 22 sessions of run 2 (11 A and 11 B), which covered three recordings (\texttt{zh\_029}, \texttt{en\_271}, and \texttt{zh\_007}) across the four arms. In a post hoc sensitivity check, we excluded these three recordings from every arm, policy, and run. Among the remaining 45 recordings, D4, D4-off, D3, and M5 achieved 18, 19, 20, and 29 strict switches, respectively. Nine recordings switched only under M5 and none switched only under D3. The main four-arm comparison includes all 48 recordings.

\paragraph{Development.}
We used 18 recordings in three banking topics and 12 synthesized controls. At \secs{1.2}, the forced stop fired in 66 of the 72 ordinary-request sessions across two policies and two runs. Sixteen stops preceded the first query and 30 occurred with the first result pending. At the diagnostic \secs{8} limit, ten recordings met both targets on both runs. In a subsequent single run at \secs{3.2}, direct scoring passed 10/18 requests and mapped scoring passed 15/18. A conditional variant of mapped scoring reverted to the short limit when neither recognized words nor an outstanding query was available. It also passed 15/18 requests and preserved three of four acknowledgments, compared with four of four at the fixed longer limit. We retained the simpler fixed comparison. No development outcome contributes to the primary estimate.

\paragraph{Short-word probe.}
From the Mini Speech Commands excerpt, we randomly selected eight speaker identifiers with both target words, using seed 402715 and the first file in lexical order for each speaker and word. We paired the two words with the same agent reply for each speaker. These single words were recorded for keyword recognition, outside a dialogue~\cite{commands}.

\paragraph{Follow-up on the echo filter.}\label{app:filter}
After the initial probe we drew 18 further speaker identifiers from the same excerpt, excluding the original eight (seed 905217). Three speakers were assigned to each English agent sentence. Both words from a speaker were tested under both policies and two runs, with the text-based echo filter enabled or bypassed, for 288 additional sessions. We held mapped scoring and $H=\secs{3.2}$ fixed. The filter compares recognized words with recent agent text and can reject short sequences that match characters in order. Bypassing this check was the only change. Neither condition included physical echo.

\section{Written decisions and role profiles}\label{app:profiles}

\paragraph{Earlier action evaluation.}
We evaluated a fixed Bailian \texttt{decision-model-preview} judge on 108 written examples after development on 148 others (Table~\ref{tab:action}). We adapted the original version 0.2 questions, candidate descriptions, and state format, and set the proactive interruption threshold to 0.2 on 16 development examples. We accepted any annotated action or the specified pace.

\begin{table}[htbp]
\centering\small
\caption{Agreement with acceptable actions or the target pace on the earlier written set. Percentages are rounded to whole numbers.}
\label{tab:action}
\begin{tabularx}{.94\linewidth}{@{}Lrrr@{}}
\toprule
Decision & Original & Adapted & Adapted count \\
\midrule
Overlapping speech & 54\% & 100\% & 24/24 \\
Response after silence & 40\% & 95\% & 19/20 \\
Need for listener feedback & 67\% & 96\% & 23/24 \\
Conversational pace & 75\% & 92\% & 22/24 \\
Proactive interruption & 56\% & 88\% & 14/16 \\
\bottomrule
\end{tabularx}
\end{table}

On the 12 bilingual overlap scenarios, the original judge continued in all eight cases that called for a response. The adaptation separated the agent's utterance from the interjection. The scoring rule accepted several ways of addressing a question. On the 48 matched-duration questions in Section~\ref{sec:text}, Jev always yielded with the general prompt and always finished first with the adapted prompt. Both received full credit.

\paragraph{A second judge.}
We also supplied the same general question, state, and alternatives to \texttt{gpt-5.4-mini-2026-03-17} with reasoning effort set to none. It selected an acceptable action on 142/144 matched-duration inputs and followed both conventions in 20/24 context pairs. This model returned an action directly. Jev used a threshold policy. A rule based on the development-set maximum acknowledgment length of three characters or words passed 70/144, and always yielding passed 96/144.

\paragraph{Profile comparison.}
Using \texttt{jev-latest}, we evaluated three profiles on the same 108 held-out examples and 16 additional English controls, with 563 successful judge requests. Lyra follows the inferred pace. Interviewer allows proactive interruption across paces. Support disables proactive interruption and lowers the threshold for yielding. Lyra and Interviewer each yielded in 14/24 overlaps but differed in listener feedback (Table~\ref{tab:profiles}). These counts reflect joint changes in role descriptions, thresholds, and permissions.

\begin{table}[htbp]
\centering\small
\caption{Offline actions under three profiles on identical inputs. Stop includes any action ending the current utterance.}
\label{tab:profiles}
\begin{tabularx}{\linewidth}{@{}lLrrr@{}}
\toprule
Split & Action & Lyra & Interviewer & Support \\
\midrule
Held-out & Proactive interruption & 8/16 & 8/16 & 0/16 \\
 & Immediate yield & 14/24 & 14/24 & 19/24 \\
 & Listener feedback & 14/24 & 8/24 & 8/24 \\
\addlinespace
Control & Proactive interruption & 2/4 & 3/4 & 0/4 \\
 & Stop during overlap & 3/6 & 5/6 & 6/6 \\
\bottomrule
\end{tabularx}
\end{table}

\section{Complementary speech evaluations}\label{app:other}

\subsection{Overlap, pauses, and role descriptions}

In an earlier Full-Duplex-Bench v1.5 evaluation~\cite{fdb15}, the controller paused playback at a specified overlap duration. In the present system a provisional query leaves playback running. These intervals therefore have different interpretations.

We used 25 noisy examples per condition and Grok-4.3 for replies. A bundled update increased the pause interval from \ms{400} to \ms{1000}, added an option for speech addressed elsewhere, filtered voices at least 10\,dB below the caller's reference level, suppressed prompts during user speech, and capped listener feedback at three words. The median interval from overlap onset to the end of the current utterance rose from \secs{0.36} to \secs{3.32} after a backchannel and from \secs{0.54} to \secs{1.21} after an interruption. The number of interruptions scored as answered changed from 13/25 to 14/25. These changes cannot be attributed to the pause interval alone.

On 50 conversational pauses from CANDOR~\cite{candor} and 50 synthetic pauses in Full-Duplex-Bench v1.0~\cite{fdb10}, suppressing prompts during user speech reduced premature responses from nine to six and from six to three, respectively. Capping feedback at the scorer's three-word cutoff left four and three errors. On six TurnBench~\cite{turnbench} conversations used to select questions and thresholds, interruption recall was 0.92. End-of-turn recall was 0.67 at a false-positive rate of at most 0.10.

Four roles received 12 matched recordings, three each of extended speech, pauses, interruptions, and silence. Adding a role description increased the proportion of expected pairwise orderings for backchannel frequency from 0.25 to 0.83. The tutor, companion, support agent, and interviewer produced 7.5, 3.0, 2.3, and 1.0 backchannels per minute. All four eventually yielded during overlap, including the tutor expected to finish its explanation.

\subsection{Detecting the end of a user turn}

We evaluated endpoint timing~\cite{raux2008} using Jev, SmartTurn v3.2, and a rule requiring agreement between their thresholded scores. We used the Mandarin and English validation splits of eot-bench v1.0~\cite{eotbench} (revision \texttt{ca9d98a}), with 344 turns and 9,441 scoring points in Mandarin and 400 turns and 11,191 points in English. The protocol simulates \ms{500} of transcript delay. We chose the fusion rule and thresholds on the evaluation splits, so these are development results.

\begin{table}[!htbp]
\centering\small
\caption{Endpoint delay (ms) at two false-cutoff rates and false cutoffs (\%) at a fixed delay on eot-bench v1.0. Values come from the \href{https://github.com/native-bond-lab/Jev-Interaction/blob/06fee7deb27c14ae6774472d99056e705256e1ea/docs/benchmarks.md\#L140-L176}{Jev-Interaction benchmark report}. SmartTurn and VoxTurn were scored throughout each pause. The LiveKit score was held fixed at the value obtained \ms{200} into the pause.}
\label{tab:endpoint}
\setlength{\tabcolsep}{3.5pt}
\begin{tabularx}{\linewidth}{@{}Lrrrrrr@{}}
\toprule
 & \multicolumn{3}{c}{\textbf{Chinese}} & \multicolumn{3}{c}{\textbf{English}} \\
\cmidrule(lr){2-4}\cmidrule(l){5-7}
\textbf{Method} & \textbf{2\% (ms)} & \textbf{5\% (ms)} & \shortstack[r]{\textbf{300 ms}\\\textbf{(\%)}} & \textbf{2\% (ms)} & \textbf{5\% (ms)} & \shortstack[r]{\textbf{300 ms}\\\textbf{(\%)}} \\
\midrule
Jev (text) & 1119 & 839 & 34.5 & 1552 & 924 & 36.7 \\
SmartTurn v3.2 (audio) & 1274 & 891 & 40.1 & 1763 & 1045 & 32.8 \\
\textbf{Jev + SmartTurn} & 1050 & 783 & 32.2 & 1248 & 835 & 29.6 \\
\addlinespace[3pt]
VoxTurn v1 & 1078 & 806 & 25.0 & 1000 & 462 & 8.5 \\
LiveKit Turn Detector v1 & 1006 & 799 & 20.6 & 991 & 543 & 9.9 \\
\bottomrule
\end{tabularx}
\end{table}

At a 5\% false-cutoff rate (Table~\ref{tab:endpoint}), the joint rule reduced delay relative to the faster individual signal by \ms{56} in Mandarin and \ms{89} in English. VoxTurn and LiveKit were faster than the joint rule in English at that rate. The English delay for VoxTurn v1 was \ms{462} in the Jev-Interaction evaluation and \ms{669} in Xiao's separate evaluation~\cite[Table~4]{voxturn}. At a fixed \ms{300} delay, VoxTurn and LiveKit had lower false-cutoff rates than the joint rule in both languages.

\begingroup
\linespread{0.96}\small\raggedright
\bibliographystyle{IEEEtran}
\bibliography{references}
\endgroup
\end{document}